\documentclass[a4paper,11pt]{article}

\usepackage{jinstpub} 

\usepackage[T1]{fontenc}
\usepackage{graphicx}
\usepackage{amsmath}
\usepackage{booktabs}
\usepackage{microtype}

\usepackage{lineno}

\usepackage{url}
\usepackage{multirow}

\usepackage{subcaption}
\usepackage{gensymb}
\usepackage{comment}
\usepackage{bm}

\newcommand{\code}[1]{\texttt{#1}}

\title{Validation of the CRPropa plugin for magnetic monopole and dyon propagation}
\author[a,b,1]{Peiwen Mi,\note{Corresponding author.}}
\author[a]{Ala'a~AL-Zetoun,}
\author[a]{Igor Ostrovskiy}
\author[a]{and Daniele Perri}

\affiliation[a]{Institute of High Energy Physics, Chinese Academy of Sciences, 19B Yuquan Road, Beijing 100049, China}
\affiliation[b]{School of Physical Sciences, University of Chinese Academy of Sciences, 19A Yuquan Road, Beijing 100049, China}

\emailAdd{mipw@ihep.ac.cn}

\begin{document}

\abstract{The propagation of magnetic monopoles through Galactic magnetic fields is central to modeling their expected signatures at Earth -- arrival directions, energies, and fluxes. This work presents the validation of a purpose-built extension to the CRPropa framework that provides two propagators -- a Boris-push and a Cash-Karp integrator -- together with a dedicated radiation-loss module adapted to the simulation of magnetically charged particles (monopoles and dyons). As magnetically charged particles in some models are expected to be non-relativistic, the plugin also extends the default interfaces of CRPropa to handle non-relativistic particles. We validate each component of the plugin against analytical solutions of the equations of motion, covering the non-relativistic and relativistic regimes, and quantify the achievable numerical accuracy across a range of particle masses, magnetic charges, and magnetic field strengths. As an application-level check, monopoles are assumed to be emitted by plausible astrophysical sources in the Galaxy -- magnetars and supernova remnants -- and tracked through the available model of the Galactic magnetic field. The resulting sky distributions are compared with analytical expectations. Good agreement across all levels establishes the module as a reliable tool for quantitative monopole propagation.}


\maketitle

\section{Introduction}
\label{sec:intro}

Magnetic monopoles (MMs) are predicted in a wide class of theories beyond the Standard Model~\cite{tHooft:1974kcl}, and recent model-building has motivated MMs with masses far below the GUT scale~\cite{Pesut:2026fyl}. 
Particles carrying both electric and magnetic charges, known as dyons~\cite{Schwinger:1966nj, Schwinger:1969ib}, arise in a wide range of theoretical frameworks, including grand unified theories (GUTs)~\cite{witten1979dyons, LYi:1982ibm}, Einstein–Yang–Mills theories~\cite{Bjoraker:2000qd}, and models of electroweak symmetry breaking~\cite{Cho:1996qd}.
Cosmic rays (CRs) are one of the primary channels for searching for MMs, with several works investigating the possibility that they could explain some of the puzzling features of the highest-energy CRs~\cite{crs_are_mms_1996, crs_are_not_mms_1999, Padgett:2026wdr, Cho_2024, Frampton:2024shp, CRpropaMM}. This motivates dedicated studies in which magnetically charged particles, as primordial relics or from astrophysical sources, are propagated through the Galactic magnetic field to predict their arrival directions and fluxes at Earth. 

CRPropa is a publicly available Monte Carlo (MC) simulation framework developed for studying the propagation of CRs and secondary particles in galactic and extragalactic environments~\cite{crpropa_2022}. For magnetically charged particles, such propagation is numerically challenging because they are (i) non- or mildly relativistic in some of the scenarios; (ii) subject to large deflections and acceleration in the coherent Galactic field; and, in the case of low-mass particles, (iii) expected to radiate significantly during acceleration. None of these is handled by the built-in CRPropa modules, which target ultra-relativistic, electrically charged particles. This motivated the development of a dedicated plugin, whose physics output has already been used in Ref.~\cite{CRpropaMM}.

This paper documents the thorough validation of the plugin. The structure is as follows. Section~\ref{sec:plugin} describes the module architecture. Section~\ref{sec:validation} presents the analytical validations at increasing levels of complexity. Section~\ref{sec:application} reports application-level tests using plausible astrophysical point sources of MMs and the UF23 magnetic field model. Section~\ref{sec:summary} summarizes the work.

\section{Plugin architecture}
\label{sec:plugin}

CRPropa is designed primarily for high- and ultra-high-energy CRs (UHECRs), which propagate at speeds close to the speed of light. Its original propagation modules are therefore well suited to electrically charged particles in this regime. Magnetically charged particles, including both MMs and dyons, require a more general treatment, as they may travel much slower than the speed of light depending on their masses and kinetic energies, and the magnetic field can change both their directions and energies drastically. The plugin accomplishes this with the following specific additions:
\begin{itemize}
  \item \code{MParticleState:} A class derived from CRPropa's \texttt{ParticleState}. On top of the inherited particle ID, energy, position, and direction, it stores the particle's mass and magnetic charge. Importantly, it adds the kinetic energy variable in addition to existing ``energy'' one, which is treated as total energy to disambiguate the two, and handles relevant calculations using the finite-mass relativistic relations. In particular, the Lorentz factor, velocity, and momentum retain the rest-mass contribution that was omitted under the ultra-relativistic approximation in the original class. The new class maintains the original interfaces to remain backward compatible with the base CRPropa structure, while adding new ones to more conveniently handle non-relativistic cases. Finally, it also naturally handles cases when both electric ($q$) and magnetic ($g$) charges are present (inferred from the particle ID), allowing both MMs ($q$ = 0) or dyons ($q \neq$ 0) to be propagated in the simulation.
  
  \item \code{MCandidate} and \code{MSource:} The candidate and source containers that preserve magnetically charged particle information throughout the simulation chain. \texttt{MCandidate} is designed as a collection of four snapshots, corresponding to the source state, the state of the parent particle at the time of creation, and the previous and current states. At the same time, it preserves the simulation bookkeeping inherited from \texttt{Candidate}. Before propagation begins, each particle is initialized through the configured source features, with \texttt{SourceParticleMonopole} supplying magnetic-charge-related properties, namely its particle ID, mass, and magnetic charge. After each module has been evaluated, the updated particle state is copied back to the base current state, making the resulting trajectory and energy accessible through the candidate interface. This design incorporates the additional magnetic-charge properties while retaining the compatibility with the modular CRPropa architecture.
  
  \item \code{MonopolePropagationBP} and \code{MonopolePropagationCK:} Two classes that generalize the original Cash-Karp~\cite{CashKarp1990} and Boris push~\cite{Boris1970} propagation routines to use the equation of motion suitable for MMs and dyons:
  \begin{equation}
      \frac{d\textbf{p}}{dt} = g\textbf{B} + q\textbf{v}\times\textbf{B},
  \end{equation}
  where \textbf{B} is the magnetic field vector, while \textbf{p} and \textbf{v} are the particle's momentum and velocity vectors at time $t$, respectively. The electric-charge term will only bend the trajectory and does not change the particle's energy, whereas the magnetic-charge term acts along the magnetic field and can accelerate or decelerate the particle. The propagators must therefore update both the magnitude and the direction of the momentum.
  
  \texttt{MonopolePropagationBP} splits the motion into spatial drifts and momentum updates, combining two half-step momentum updates due to the magnetic-charge force with a rotation induced by the electric-charge force. \texttt{MonopolePropagationCK} evaluates six intermediate stages using the embedded coefficients to advance the particle state. Both custom modules support fixed or adaptive step sizes. Field information is supplied through the base CRPropa field interface, so the existing field models can be used without being reimplemented.
  
  \item \code{MonopoleRadiation:} This module describes the continuous radiative loss of an accelerating magnetically charged particle. In analogy with the built-in \texttt{Synchrotron} module for electrically charged particles, the power radiated by a moving point-like magnetic charge is obtained by applying electromagnetic duality to the relativistic generalization of the Larmor formula:
    \begin{equation}
        P=\frac{\mu_0g^2}{6\pi m^2c^3}\gamma^2
        \left(
            \left(
                \frac{d\mathbf{p}}{dt}
            \right)^2
            -\frac{1}{c^2}
            \left(
                \frac{dE}{dt}
            \right)^2
        \right)
        =\frac{\mu_0g^2}{6\pi m^2c^3}
        \left(
            \mathbf{F}^2+\frac{\gamma^2}{c^2}|\mathbf{v}\times\mathbf{F}|^2
        \right),
    \label{eq:radiation}
    \end{equation}
    where $P$ is the radiated power, $m$ is mass, $\mu_0$ is the vacuum permeability, $c$ the speed of light, $\gamma$ is the Lorentz factor, $E$ is the total energy, and $\mathbf{F}$ is the force. A magnetically charged particle can radiate under both parallel and transverse acceleration. The module evaluates the instantaneous radiated power and deducts the corresponding energy after each propagation step. Together with the new particle state and propagation modules, this enables the acceleration and associated radiation of massive magnetically charged particles to be simulated within CRPropa.
\end{itemize}

\begin{figure}[htpb]
    \centering
    \includegraphics[width=0.9\textwidth]{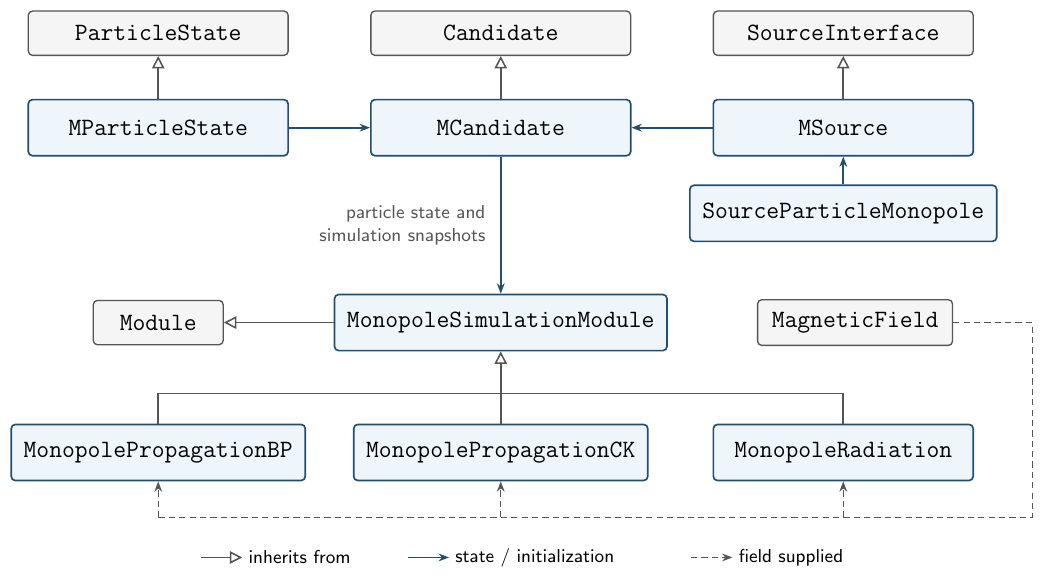}
    \caption{Schematic overview of the MM plugin architecture. The plugin (blue) extends CRPropa (grey) at three levels: particle state, source/candidate containers, and propagation/radiation modules. All components interface with the corresponding base classes in CRPropa, preserving the modular structure of the framework.}
    \label{fig:architecture}
\end{figure}

Each added module inherits from or interfaces with the corresponding base classes, preserving compatibility with the existing CRPropa pipeline. Figure~\ref{fig:architecture} provides a schematic overview of the plugin, illustrating the relation between the new components and the rest of the framework. 

The following section presents a series of validation tests, where the numerical results from both propagators are compared against exact analytic solutions for MM or dyon motion.

\section{Validation against analytic solutions}
\label{sec:validation}

\subsection{One-dimensional motion: monopole in a uniform field}

As the first validation test, we consider an MM accelerated from rest in a uniform magnetic field $\mathbf{B} = B\hat{\mathbf{z}}$, ignoring the effects of radiation. This provides the simplest analytically solvable benchmark and directly tests the implementation of finite-mass relativistic kinematics. The displacement and velocity at time $t$, measured in the observer's inertial frame, are given by~\cite{Gibbs_RelativisticRocket}:
\begin{equation}
    z(t) = \frac{c^2}{a}
    \left[
    \sqrt{1+\left(at/c\right)^2}-1
    \right]
    = \frac{mc^2}{gB}
    \left[
    \sqrt{1+\left(\frac{gBt}{mc}\right)^2}-1
    \right],
\end{equation}
\begin{equation}
    v(t) = \frac{at}{
    \sqrt{1+\left(at/c\right)^2}}
    = \frac{gBt/m}{
    \sqrt{1+\left(gBt/mc\right)^2}
    },
\end{equation}
where $z(t)$ and $v(t)$ are the displacement and velocity at time $t$ and $a$ is the proper acceleration. At early times, the equations reduce to the classical non-relativistic case, with displacement proportional to $t^2$ and velocity proportional to $t$. As the MM gains energy, relativistic effects become important -- the velocity approaches the speed of light, and the displacement grows linearly with time.

\begin{figure}[htpb]
    \centering
    \begin{subfigure}[b]{\textwidth}
        \centering
        \includegraphics[width=\textwidth]{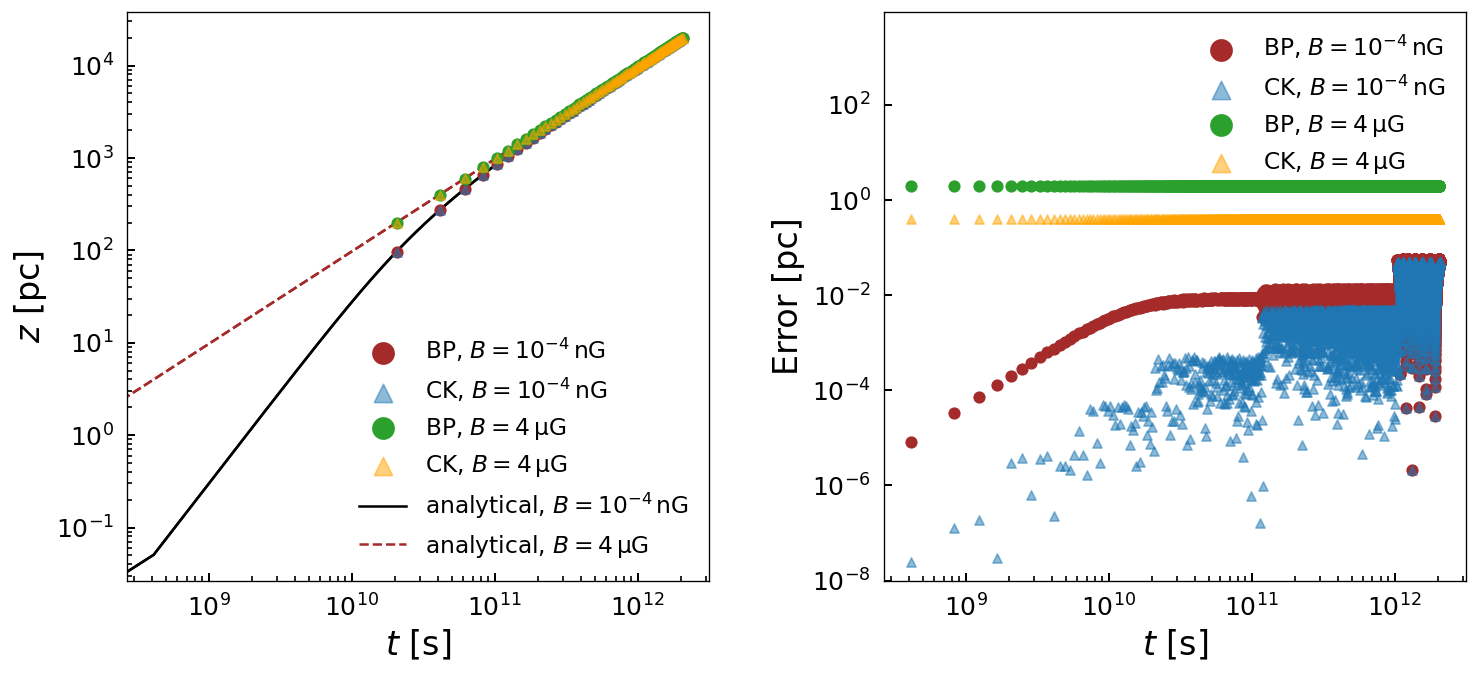}
        \caption{Longitudinal displacement vs. time}
        \label{fig:LowEnergy_position}
    \end{subfigure}
    
    \vspace{0.5em}
    
    \begin{subfigure}[b]{\textwidth}
        \centering
        \includegraphics[width=\textwidth]{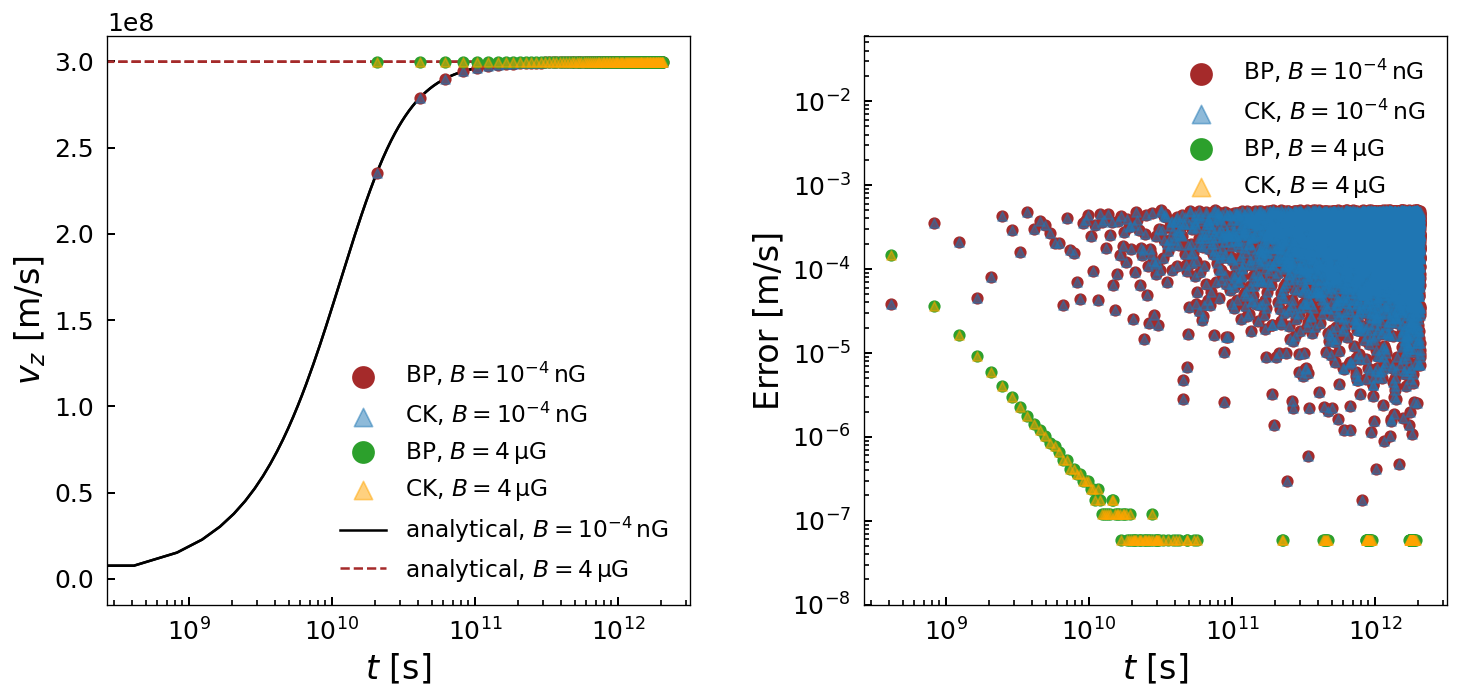}
        \caption{Longitudinal velocity vs. time}
        \label{fig:LowEnergy_velocity}
    \end{subfigure}
    \caption{Acceleration of an MM with 1 TeV/c$^2$ mass and magnetic charge $g_{\rm D}$ in a uniform magnetic field $\vec{B} = B \vec{e_z}$ of strength 10$^{-4}$ nG and 4 \textmu G, with radiation excluded. Results from the BP (circles) and CK (triangles) methods are compared to analytical predictions (black solid and brown dashed lines). For both the displacement \textbf{(a)} and velocity \textbf{(b)}, the left panels show the time evolution, and the right panels show the absolute deviations from the analytical result. Propagation ends at 20~kpc. The field-strength dependence of the numerical error is discussed in the text.}
    \label{fig:LowEnergy}
\end{figure}

 We propagate MMs using both the BP and CK integrators with a variety of masses (from 1 to 10$^{13}$ TeV/c$^2$) and magnetic charges (from 1 to 6 $g_{\rm D}$) under different magnetic-field strengths -- 4 \textmu G and 10$^{-4}$ nG -- representative of Galactic~\cite{Jansson:2012rt} and intergalactic~\cite{Acciari_2023} magnetic environments, respectively. Figure~\ref{fig:LowEnergy} compares the numerical trajectories and velocities against the analytical solutions for a 1 TeV/c$^2$ MM with one unit of Dirac magnetic charge in both field regimes. The absolute deviations between the analytical and numerical results are also shown.
Here, red and green circles denote the BP numerical results for an MM propagating in intergalactic (B = 10$^{-4}$ nG) and Galactic (B = 4 \textmu G) magnetic environments, respectively, while blue and orange triangles represent the corresponding CK results. The simulation results practically overlap with the analytical solutions across both field configurations, validating the implementation of finite-mass relativistic kinematics in diverse field environments. 

As illustrated in Figure~\ref{fig:LowEnergy_position}, the Galactic scenario exhibits a larger spatial error. This occurs because increasing the magnetic-field strength or magnetic charge, or decreasing the MM's mass, causes the velocity to evolve more rapidly within a single integration step. Since the updated position is computed by integrating velocity over each step, larger velocity gradients across a step lead to greater errors in position. Even so, increasing the magnetic field strength by a factor of $4\times10^7$ raises the spatial error by only about two orders of magnitude, keeping it below 2 pc over a total propagation distance of 20 kpc. The spatial error plateaus once the particle becomes ultra-relativistic, because both the numerical and analytical velocities approach $c$ and no significant additional error accumulates, leaving a nearly constant displacement offset. Owing to its higher-order integration scheme, the CK integrator can achieve higher spatial accuracy than BP, making it preferable when precise trajectories are required. This was also noted in CRPropa 3.2~\cite{crpropa_2022}. In contrast, the velocity deviations in Figure~\ref{fig:LowEnergy_velocity} generally decrease because the larger Lorentz factor suppresses relative changes in velocity.

\begin{figure}[htpb]
    \centering
    \begin{subfigure}[b]{\textwidth}
        \centering
        \includegraphics[width=\textwidth]{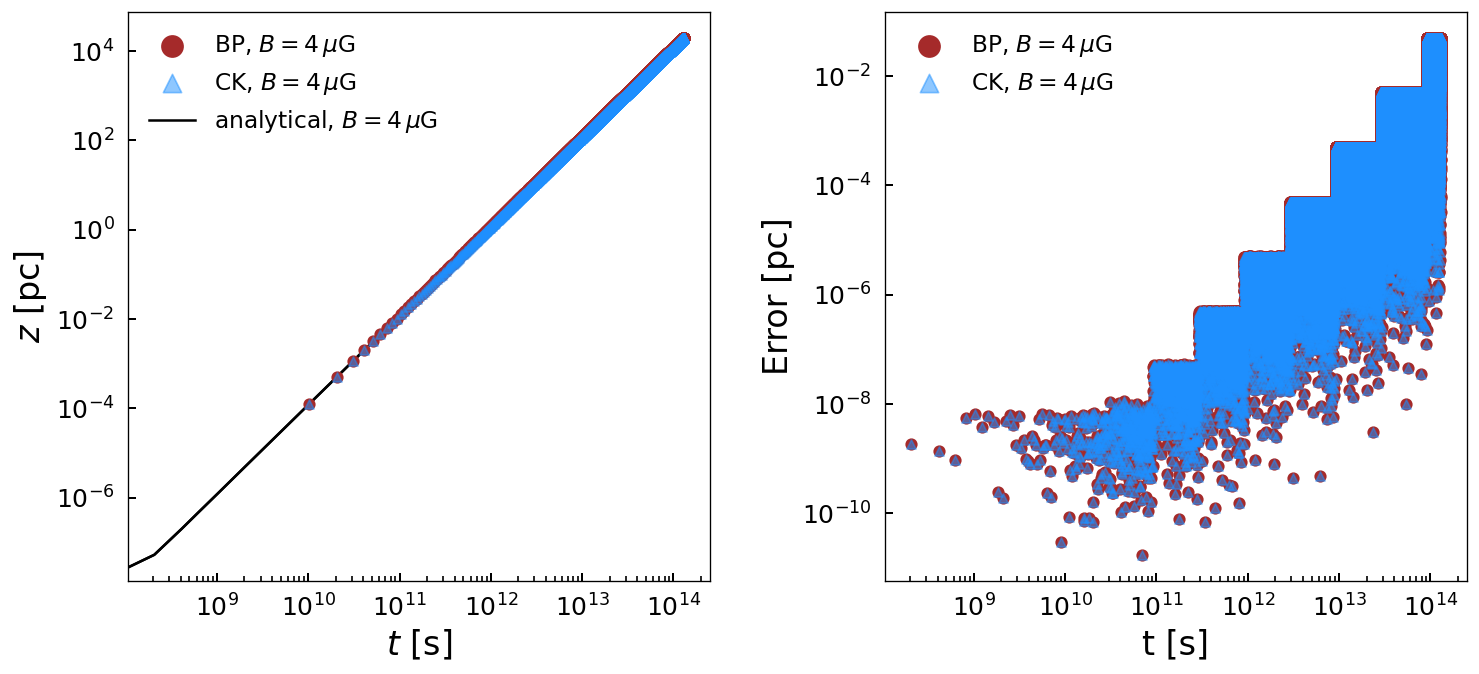}
        \caption{Longitudinal displacement vs. time}
        \label{fig:LowEnergy_position_heavyMM}
    \end{subfigure}
    
    \vspace{0.5em}
    
    \begin{subfigure}[b]{\textwidth}
        \centering
        \includegraphics[width=\textwidth]{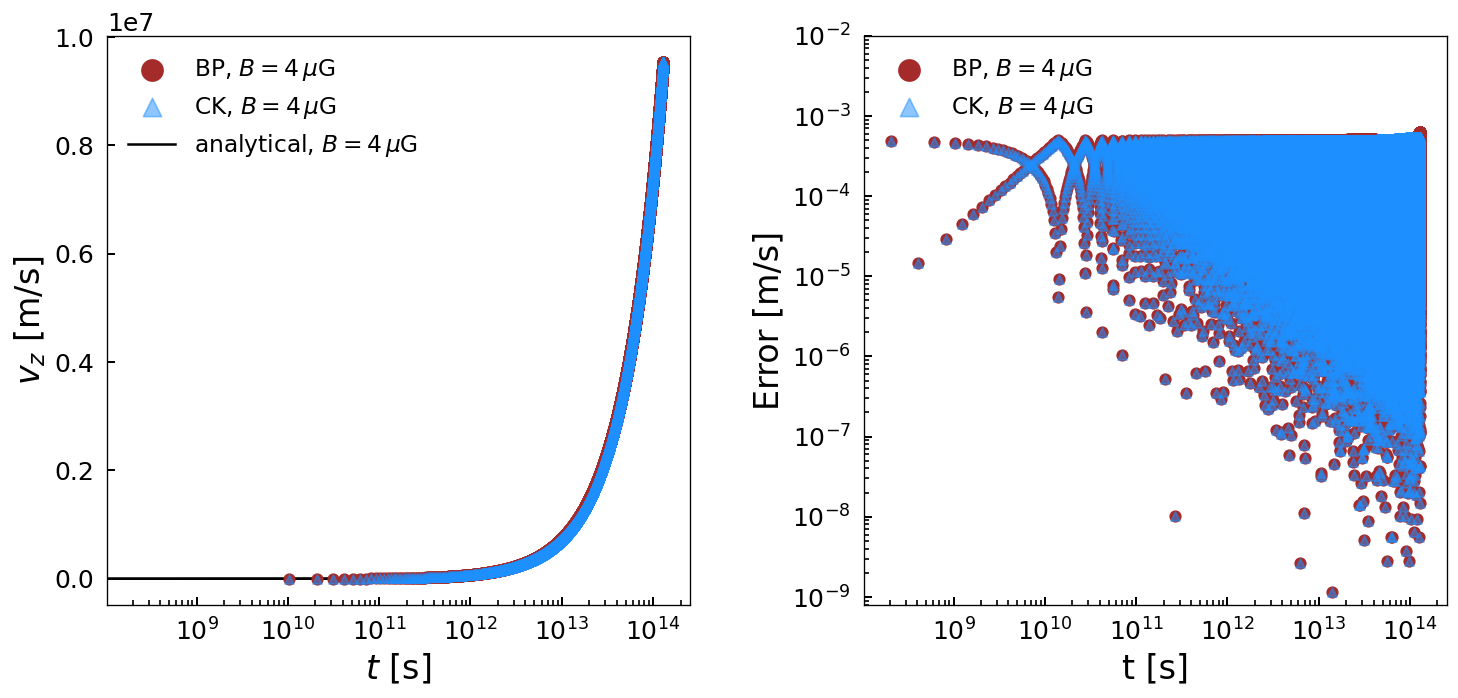}
        \caption{Longitudinal velocity vs. time}
        \label{fig:LowEnergy_velocity_heavyMM}
    \end{subfigure}
    \caption{Same as Figure~\ref{fig:LowEnergy}, but for an MM with a mass of $10^{13}$~TeV/c$^2$ in a magnetic field of 4~\textmu G. Due to its large mass, the MM remains in the non-relativistic regime throughout the simulation, which terminates after a displacement of 20 kpc.}
    \label{fig:LowEnergy_heavyMM}
\end{figure}

To test the non-relativistic regime, we consider a GUT-scale MM ($m = 10^{13}$ TeV/c$^2$, $g = g_{\rm D}$) propagating in the Galactic environment. Due to its large mass, the MM experiences a much weaker acceleration and remains non-relativistic throughout the propagation, reaching a final velocity of only about 0.03$c$ after traveling 20 kpc. As shown in Figure~\ref{fig:LowEnergy_heavyMM}, both BP and CK closely reproduce the analytical solutions with virtually identical accuracy. 
The absolute position error stays below 0.05 pc over the entire 20 kpc propagation distance, while the velocity error remains below $10^{-3}$ m/s. These one-dimensional benchmarks establish the reliability of both integrators across non-relativistic and ultra-relativistic regimes over a broad parameter space.

\subsection{Two-dimensional trajectory: relativistic regime}
\label{subsec:2D}

In the two-dimensional case, a relativistic MM moves on the $x-y$ plane in the presence of a uniform magnetic field pointing in the +$y$ direction. The MM with an initial kinetic energy of 0.1 PeV is launched along an initial direction proportional to (0.1, -1, 0), i.e., obliquely to the field, and propagated over a trajectory length of 30 kpc without radiation losses. The numerical result is compared with the analytical trajectory derived by MacColl~\cite{maccoll1938motion}:
\begin{equation}
    x = \frac{c\mu_x}{a_B}\ln{
    \frac{\left(a_B t - \mu_y \right) + \left[\left(a_B t - \mu_y\right)^2 + \left(c^2 + \mu_x^2\right)\right]^{1/2}}
    {A - \mu_y}
    },
\end{equation}
\begin{equation}
    y = \frac{Ac}{a_B} - \frac{c}{a_B}
    \left[
        \left( a_B t - \mu_y \right)^2 + \left( c^2 + \mu_x^2 \right)
    \right]^{1/2},
\label{eq:2dy}
\end{equation}
where $x$ and $y$ are the Cartesian coordinates, $\mu_x$ ($\mu_y$) is the component of the momentum (per unit mass) perpendicular (parallel) to the magnetic field at $t$ = 0, $A = \left( c^2 + \mu_x^2 + \mu_y^2 \right)^{1/2}$, and $a_B = -\frac{F_y}{m} = -gB/m$. For a relativistic particle moving in a uniform force field, the longitudinal momentum increases linearly with the time, whereas the transverse momentum remains conserved.

\begin{figure}[htpb]
    \centering
    \includegraphics[width=\textwidth]{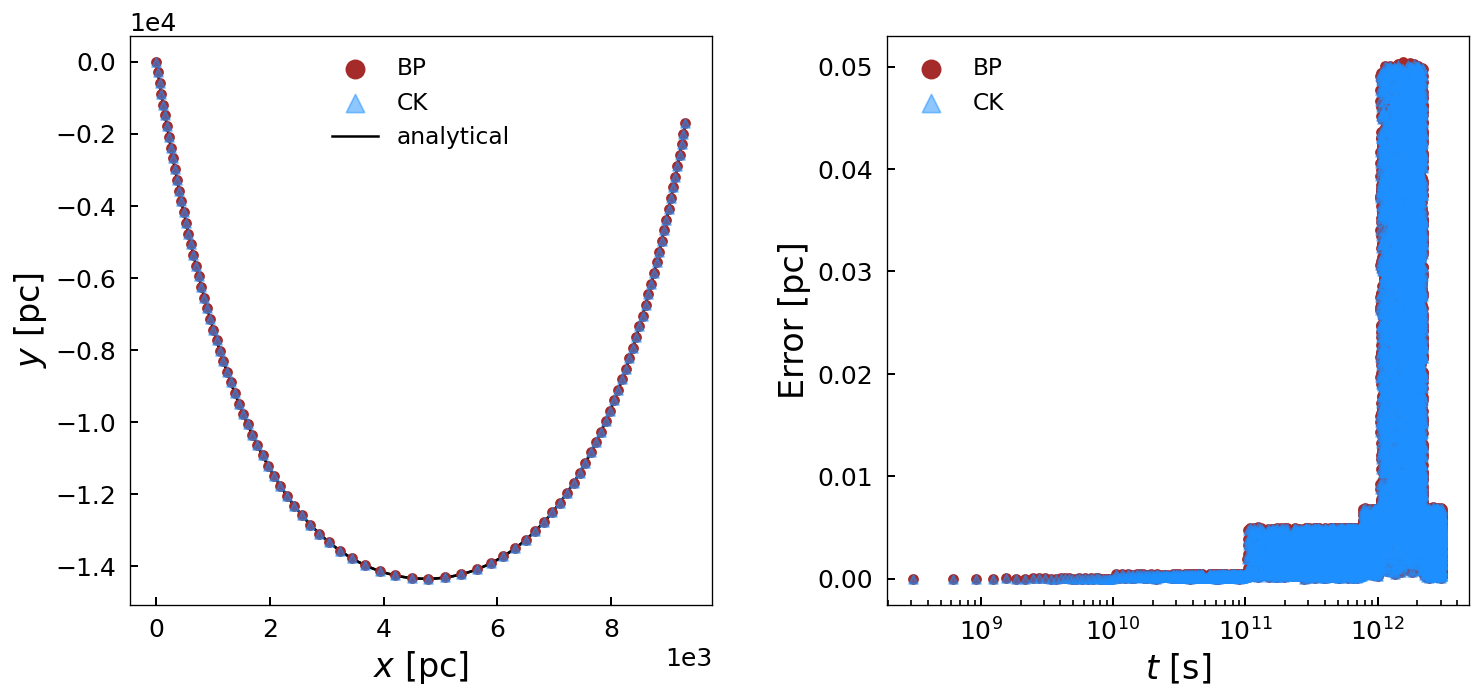}
    \caption{Trajectory of a relativistic MM (\(1~\mathrm{TeV}/c^2\), \(g_\mathrm{D}\)) in a \(10^{-4}~\mathrm{nG}\) magnetic field, with radiation excluded. The MM is launched at \(0.1~\mathrm{PeV}\) toward \((0.1, -1, 0)\). \textbf{Left:} The \(x\)--\(y\) trajectory, showing the characteristic turning point. The BP (red) and CK (blue) results overlap with the analytic solution (black). \textbf{Right:} Absolute deviation from the analytical trajectory, in parsecs.}
    \label{fig:2D}
\end{figure}

As shown in Figure~\ref{fig:2D}, for a 1 TeV/c$^2$ MM carrying a single unit of Dirac magnetic charge traversing a uniform 10$^{-4}$ nG field, representative of intergalactic magnetic-field strengths, both BP and CK closely reproduce the analytical trajectory, including the turning point. 
Since the MM is launched predominantly along the $-y$ axis, opposite to the magnetic field, the magnetic force initially decelerates the particle until it reaches the turning point, after which it accelerates along the $+y$ direction. The position error is defined as the Euclidean distance between the numerical and analytical positions at the same elapsed time. For both propagators, the maximum deviation is approximately 0.05 pc, corresponding to 2 $\times$ 10$^{-4}$ \% of the total 30 kpc path length. This close agreement is consistent with previous findings from CRPropa 3.2, which showed that differences between the BP and CK methods are expected to be negligible for UHECR propagation in intergalactic magnetic fields when sufficiently small integration steps are used to resolve the field structure and particle trajectory.

\subsection{Dyon in a uniform field}

To validate the propagation of dyons, we consider a uniform magnetic field pointing along the $+z$ direction. The magnetic charge accelerates the particle longitudinally along the field, while the electric charge induces gyromotion in the transverse $x-y$ plane. Because the magnitude of the transverse momentum remains constant, the gyroradius $r_{\rm g}$ is conserved, whereas the gyrofrequency $\omega$ decreases as the particle gains energy and its Lorentz factor $\gamma$ increases:
\begin{equation}
    r_{\rm g} = \frac{p_{\perp}}{|q|B},
    \qquad
    \omega\left( t \right) = \frac{|q|B}{\gamma \left( t \right)m}.
\end{equation}
From Eq.~\eqref{eq:2dy}, the longitudinal displacement is given by:
\begin{equation}
    z = \frac{Ac}{a_B} - \frac{c}{a_B}
    \left[
        \left( a_B t - \mu_z \right)^2 + \left( c^2 + \mu_{\perp}^2 \right)
    \right]^{1/2},
\end{equation}
where $m\mu_z$ and $m\mu_{\perp}$ are the initial longitudinal and transverse momenta, respectively. The corresponding transverse trajectory is obtained by integrating the time-dependent gyrofrequency. Consequently, the dyon follows a circular orbit of constant radius with a progressively decreasing angular frequency as it accelerates along the $+z$ axis.

\begin{figure}[htpb]
    \centering
    \begin{subfigure}[b]{\textwidth}
        \centering
        \includegraphics[width=\textwidth]{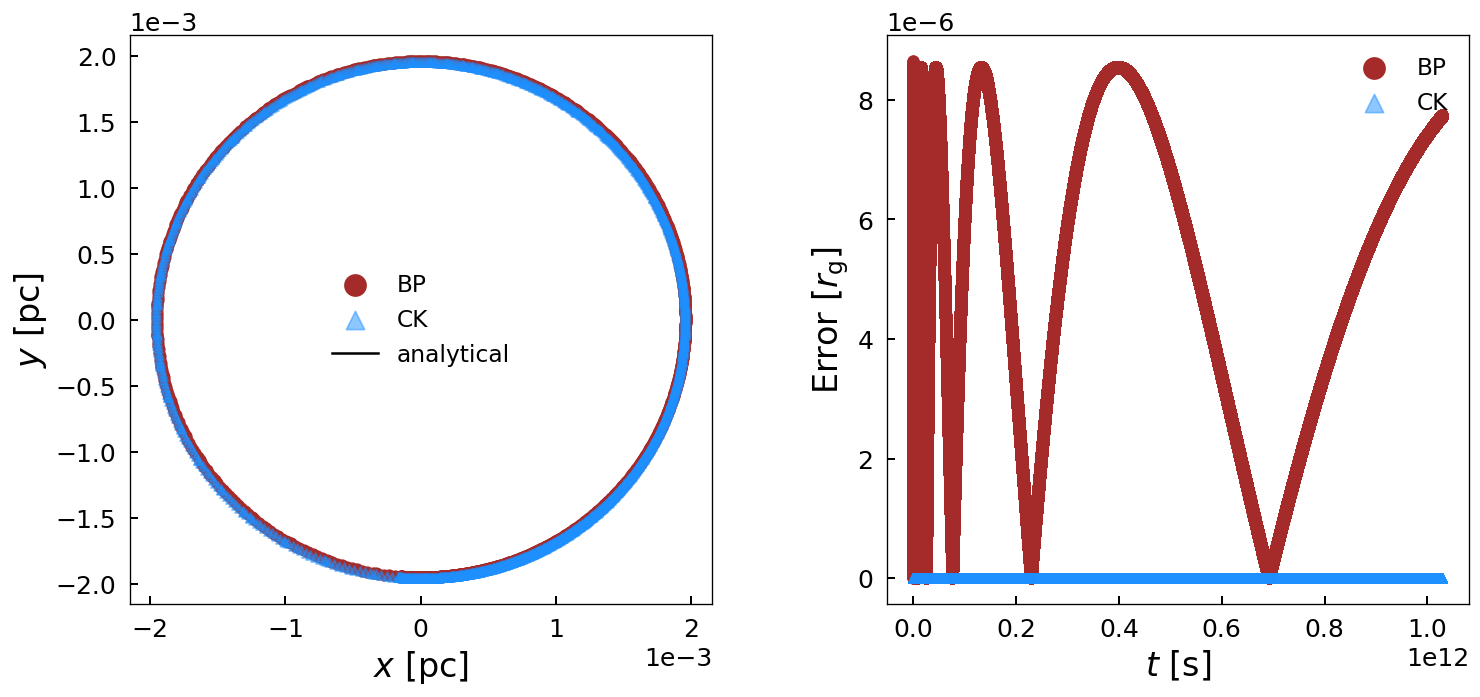}
        \caption{Transverse dynamics}
        \label{fig:dyon_para}
    \end{subfigure}
    
    \vspace{0.5em}
    
    \begin{subfigure}[b]{\textwidth}
        \centering
        \includegraphics[width=\textwidth]{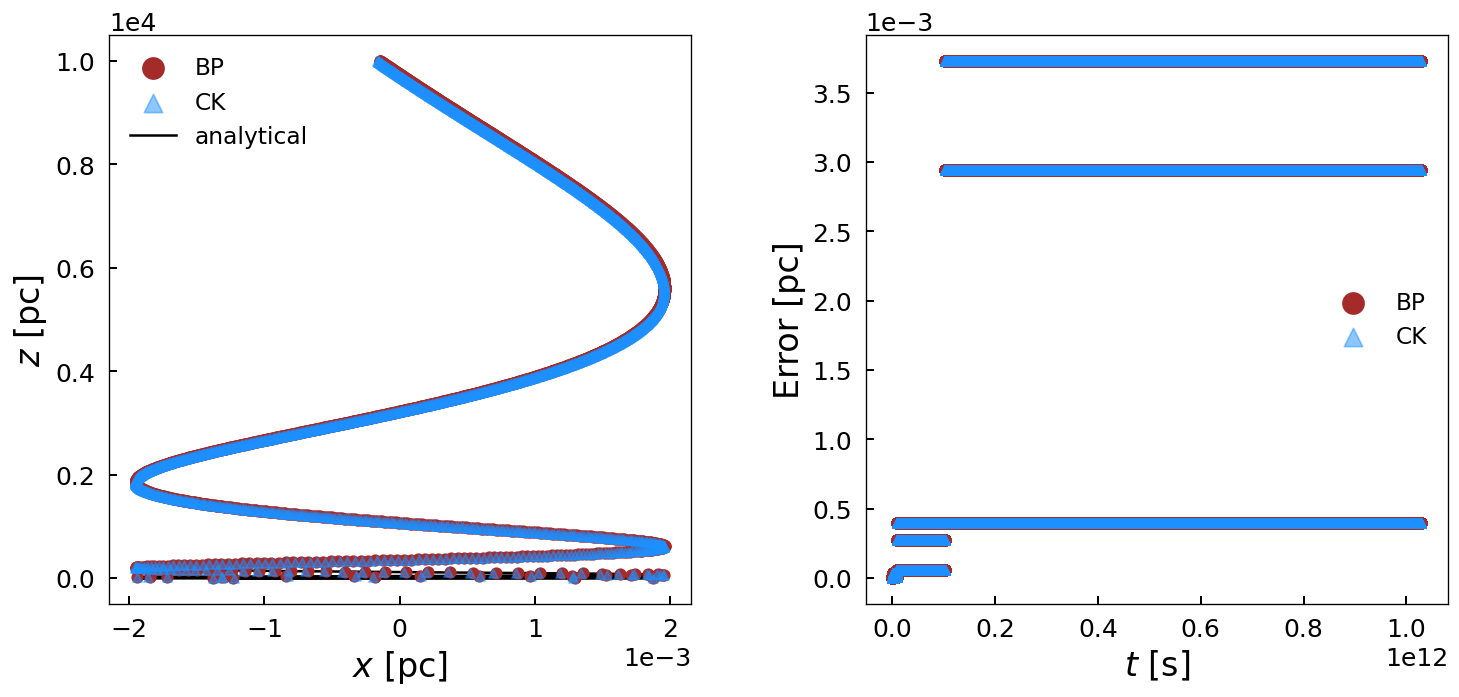}
        \caption{Longitudinal dynamics}
        \label{fig:dyon_perp}
    \end{subfigure}

    \caption{Comparison of the BP (red circles) and CK (blue triangles) numerical results with the analytical solutions (black solid lines) for a 1 TeV/\(c^2\) dyon (magnetic charge \(g_{\rm D}\), electric charge \(195e\)) with an initial kinetic energy of \(0.01~\mathrm{EeV}\) propagating in a uniform 4 \textmu G magnetic field directed along \(+z\), starting with \(p_z/p = 0.99\). Transverse dynamics in the \(x\)--\(y\) plane \textbf{(a)}, with absolute gyroradius deviation, expressed in units of $r_{\rm g}$. Longitudinal dynamics in the \(x\)--\(z\) plane \textbf{(b)}, with the absolute deviation in the longitudinal position, expressed in pc. The two error measures characterize gyroradius conservation and longitudinal positional accuracy, respectively.}
    \label{fig:dyon}
\end{figure}

Figure~\ref{fig:dyon} compares the numerical trajectories from the BP and CK propagators against the analytical solution for a dyon with mass 1 TeV/c$^2$, magnetic charge $g_{\rm D}$, and electric charge 195$e$, injected with an initial kinetic energy of 0.01 EeV in a uniform 4 \textmu G Galactic magnetic field. This electric charge is chosen arbitrarily to produce multiple gyrations within the propagation interval, allowing a detailed test of the transverse dynamics~\footnote{During this work, we identified a bug in the HepPDT particle-identification routines that causes dyons with nonzero electric charges divisible by $10e$ to be misidentified and their electric charge to be returned as zero. The bug was corrected in CRPropa through PR~\#598. Earlier CRPropa versions and other software using the affected HepPDT routines may still be affected; see Ref.~\cite{bug} for details.}.
The initial momentum satisfies $p_z/p$ = 0.99, where $x$- and $y$-components are symmetric. Radiation losses are neglected, and propagation is terminated after a total trajectory length of 10 kpc. Both integrators maintain a constant gyroradius in the transverse plane, with maximum absolute deviations of 8.65$\times 10^{-6} r_{\rm g}$ for BP and 7.22$\times 10^{-9} r_{\rm g}$ for CK, demonstrating superior gyroradius conservation by the CK method. Along the longitudinal direction, both propagators closely track the analytical $z(t)$ evolution, keeping absolute deviations below 0.004 pc throughout the propagation. These results confirm that both integrators accurately conserve transverse momentum magnitude while capturing the coupled relativistic acceleration and gyration of dyons.

\subsection{Radiation: rectilinear acceleration}

Next, we evaluate the radiation module for MMs undergoing rectilinear acceleration parallel to the magnetic field. We consider two MMs with masses of 0.1 and 1 TeV/c$^2$, each carrying a magnetic charge $g_{\rm D}$, initially at rest in a uniform 4 $\upmu$G magnetic field oriented along the $+z$ axis. Because the magnetic force is constant and parallel to the velocity, the transverse force term $|\mathbf{v}\times\mathbf{F}|$ in Eq.~\eqref{eq:radiation} vanishes, rendering the instantaneous radiated power constant, and independent of the Lorentz factor even in the ultra-relativistic regime. Consequently, the cumulative radiated energy increases linearly with elapsed time:
\begin{equation}
    E_{\rm rad} = \frac{\mu_0g^4B^2}{6\pi m^2c^3}t.
\end{equation}

\begin{figure}[htpb]
    \centering
    \includegraphics[width=\textwidth]{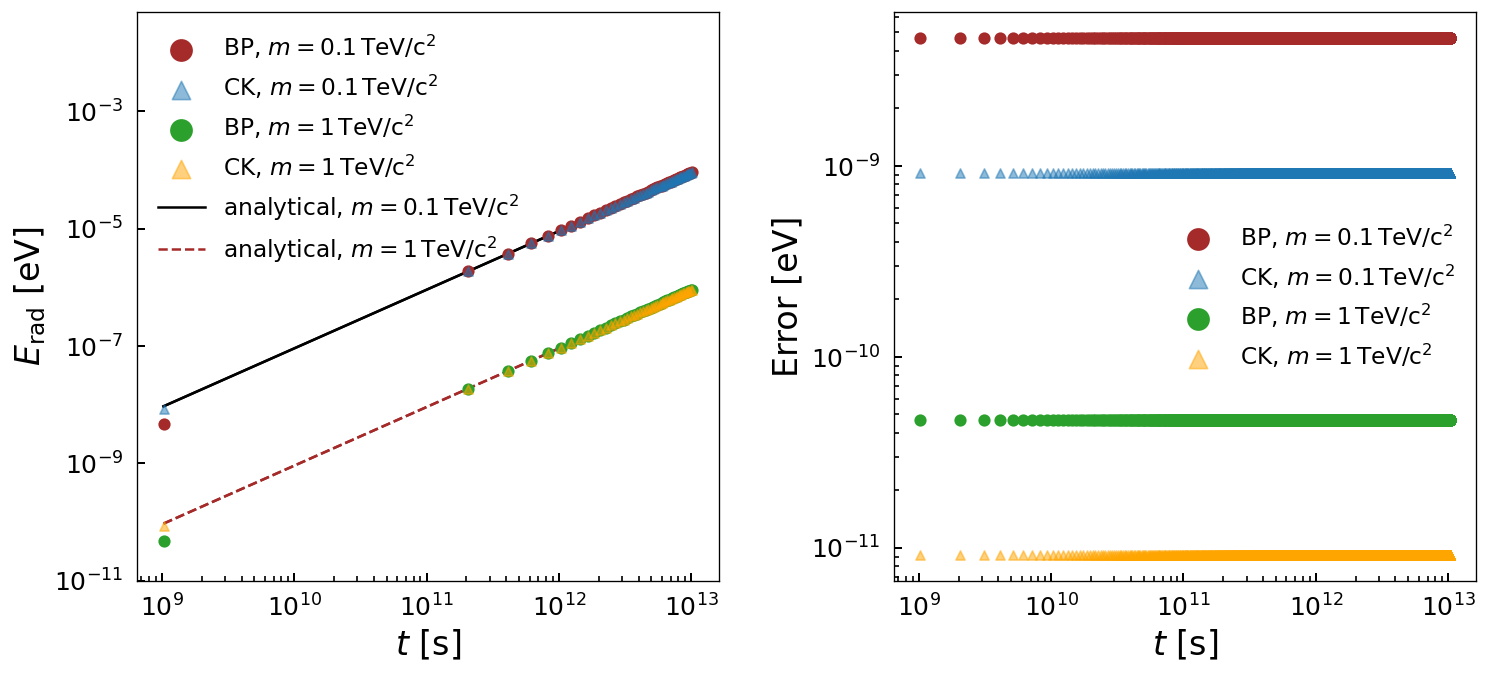}
    \caption{Cumulative radiated energy $E_{\rm rad}$ and the corresponding absolute error as functions of elapsed propagation time $t$ for MMs with masses of 0.1 and 1 TeV/c$^2$, both carrying a magnetic charge $g_{\rm D}$, accelerated along a uniform 4 $\upmu$G magnetic field over 100 kpc. \textbf{Left:} Accumulated radiated energy $E_{\rm rad}$ versus $t$ calculated using the BP (circles) and CK (triangles) propagators, compared with the analytical predictions (black solid and red dashed lines for 0.1 and 1 TeV/c$^2$, respectively). \textbf{Right:} Magnitude of the absolute error. The CK method demonstrates superior accuracy over the integrated time in both cases.}
    \label{fig:LinearRadiation}
\end{figure}

Figure~\ref{fig:LinearRadiation} presents the evolution of cumulative radiated energy for both MM masses over a total propagation distance of 100 kpc, along with the absolute deviations of the BP and CK results from the analytical predictions.
Both propagators accurately reproduce the expected linear growth in radiated energy over time. Consistent with the analytical prediction, the radiated energy scales inversely with the square of the MM mass, with the 0.1~TeV/c$^2$ MM radiating 100 times more energy than the 1~TeV/c$^2$ MM over the same time interval. The CK integrator achieves smaller absolute deviations than BP for both masses, with errors remaining nearly constant throughout propagation. By the end of the simulation, the cumulative radiated energies reach 9.39 $\times$ 10$^{-5}$~eV and 9.39 $\times$ 10$^{-7}$~eV for MM masses of 0.1 and 1~TeV/c$^2$, respectively. These radiative losses are negligible compared with the kinetic energy gained from the magnetic field, which reaches 2.54 $\times 10^{4}$~EeV. These results confirm that the radiation module accurately tracks both radiated power and cumulative radiative losses during parallel acceleration.

\subsection{Radiation: curvilinear motion}
\label{subsec:radiation_perp}

We now extend the validation to a more general case: radiation losses during curvilinear motion. In this case, we simulate both a conventionally charged MM ($m = 300$ GeV/c$^2$, $g = 6 g_{\rm D}$) and a light mini-charged MM ($m = 10$ keV/c$^2$, $g = 10^{-6} g_{\rm D}$) to test the module in the strong radiation regime. Mini-charged MMs are predicted by some dark-sector models~\cite{Brummer:2009cs,DelZotto:2016fju,GomezSanchez:2011orv,Hook:2017vyc,Hiramatsu:2021kvu,Graesser:2021vkr} and have not been excluded by direct searches. Such solutions have so far been constrained only by indirect astrophysical bounds~\cite{Graesser:2021vkr,Kobayashi:2023ryr}. Motivated by the acceleration of MMs in the external dipole fields of the magnetars, as discussed in Section~\ref{subsec:magnetars}, we adopt a benchmark initial kinetic energy of $2 \times 10^{7}$~EeV. Both MMs are injected along the \(+x\) axis into a uniform magnetic field of strength \(4~\upmu\mathrm{G}\), oriented along the \(+y\) axis, which exerts an initially perpendicular force, resulting in a curved trajectory and radiative energy loss.

To obtain a closed-form analytical baseline, we substitute the magnetic force ($\vec{F} = gB\vec{e_y}$) into Eq.~\eqref{eq:radiation}, which yields the instantaneous radiated power in terms of the transverse momentum $p_x$:
\begin{equation}
    P = \frac{\mu_0g^4B^2}{6\pi m^2c^3}
        \left(
            1 + \frac{p_x^2}{m^2c^2}
        \right).
\end{equation}
To account for the evolution of $p_x$ under radiation reaction, we adopt the radiation-reaction force from Landau and Lifshitz~\cite{Landau:1975pou}. Integrating the resulting power over proper time gives the cumulative radiated energy:
\begin{equation}
    E_{\rm rad}(\phi)=
    \frac{\mu_0g^4B^2}{6\pi m^2c^3\omega}
    \int_0^\phi
    \frac{\cosh\phi'}
    {\left(1-\beta_0^2e^{-2\delta\phi'}\right)^{3/2}}
    d\phi',
\label{eq:rad_linear}
\end{equation}
where $\tau$ is the proper time, $\phi = \omega\tau$, $\omega = gB/(mc)$, $\delta = \mu_0g^2\omega/(6\pi mc^3)$, $\beta_0$ is the initial velocity in units of $c$, and $\phi'$ is the integration variable.

\begin{figure}[htpb]
    \centering
    \includegraphics[width=\textwidth]{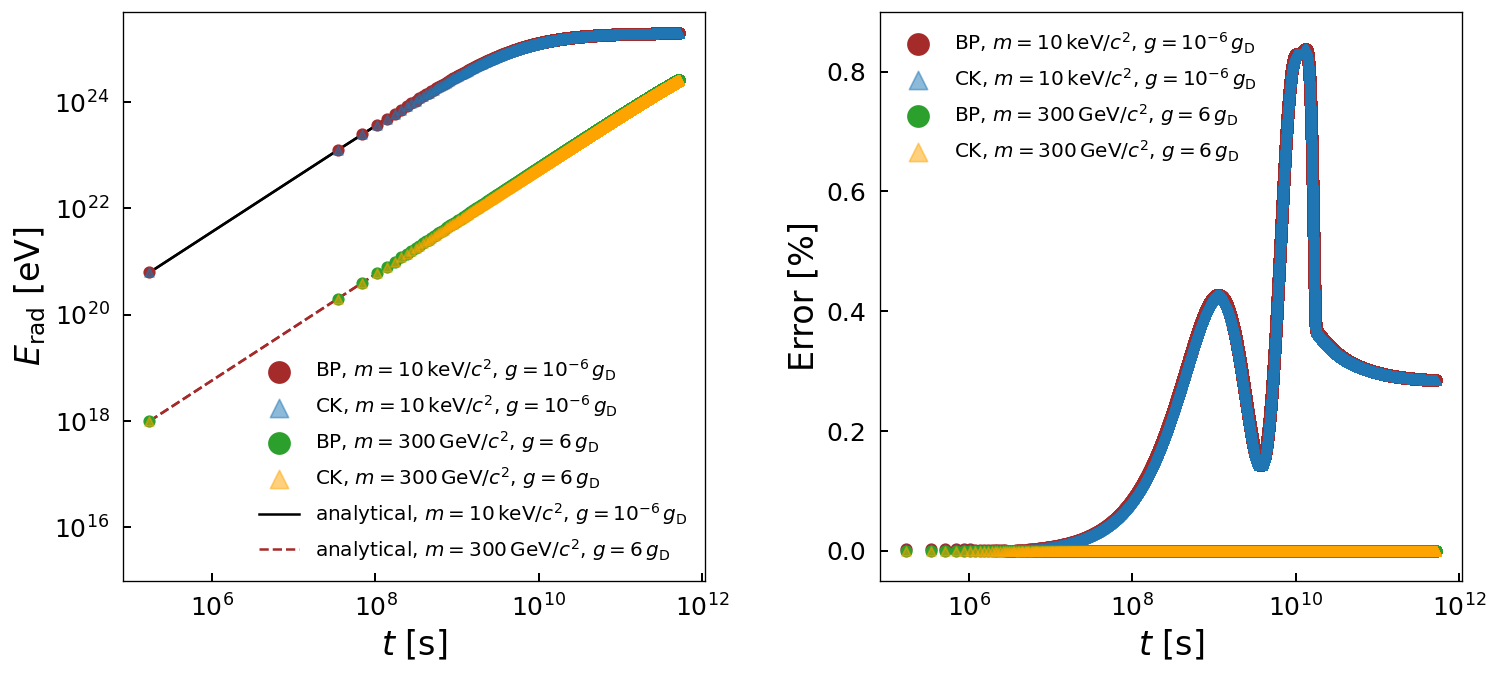}
    \caption{Cumulative radiated energy $E_{\rm rad}$ for a conventionally charged MM ($m = 300$ GeV/c$^2$, $g = 6 g_{\rm D}$) and a light mini-charged MM ($m = 10$ keV/c$^2$, $g = 10^{-6} g_{\rm D}$) in a uniform magnetic field of 4 \textmu G. \textbf{Left:} Cumulative radiated energy vs. time for the BP and CK propagators, compared with the analytical reference (Eq.~\eqref{eq:rad_linear}). \textbf{Right:} Relative deviations from the analytical reference, remaining below 0.84\% for the mini-charged MM and below $5 \times 10^{-6}$\% for the conventionally charged MM.}
    \label{fig:NonLinear_energy}
\end{figure}

Figure~\ref{fig:NonLinear_energy} shows the cumulative radiative energy loss over time for both the BP and CK propagators. 
Both the conventionally charged and mini-charged MMs exhibit non-negligible radiative losses, with the total radiated energy over the simulation interval reaching $2.61 \times 10^{6}$~EeV and $1.98 \times 10^{7}$~EeV, respectively. These correspond to around 13\% and 99\% of their initial kinetic energy. Despite the energy gained from the magnetic field during propagation, radiative losses dominate the energy evolution, reducing the final kinetic energies of the conventionally charged and mini-charged MMs to $1.74 \times 10^{7}$~EeV and $2.11 \times 10^{5}$~EeV, respectively. Note that the instantaneous radiated power of the mini-charged MM varies much more rapidly during propagation than that of the conventionally charged MM, making the numerical integration in the former case more sensitive to the step size. Therefore, the step size should be sufficiently small to resolve this variation. Using $3 \times 10^{6}$ steps over a total propagation length of 5~kpc, the relative errors remain below $5 \times 10^{-6}$\% and 0.84\%, respectively, for both the BP and CK methods.

In summary, the results of rectilinear and curvilinear acceleration verify that the radiation module can handle both weak and strong radiation regimes. The close agreement between the BP and CK methods supports the numerical stability of the module across a wide range of radiative energy losses, from negligible to significant.

\section{Application-level tests} 
\label{sec:application}

Having validated the individual components of the plugin against analytic solutions, we now turn to application-level tests that exercise the full simulation chain in realistic astrophysical settings. The purpose of these tests is to confirm that the plugin produces physically sensible results when all components are combined. We consider two plausible source classes of Galactic MMs -- magnetars and supernova remnants (SNRs) -- which bracket the range of possible injection regimes in terms of initial energy and arrival properties. For each source class, we isotropically inject 10$^7$ particles per source and parameter configuration from the source positions determined by their observed Galactic coordinates and distances from Earth.

We propagate the particles using the CK integrator implemented in the MM plugin with adaptive step sizes, enabling the dedicated radiation-loss module. The Galactic magnetic field is modeled using the UF23 suite~\cite{UF23_2024}, with the base model adopted as the reference configuration. Earth is placed at Galactocentric Cartesian coordinates (-8.2, 0, 0.025) kpc and represented by a spherical observer of radius 35 pc, chosen to conservatively account for the uncertainty in the distance from Earth to the Galactic center~\cite{earth_coord}. Each MM is tracked until one of three stopping conditions is met: (i) it enters the observer sphere, (ii) its Galactocentric distance exceeds 25 kpc, or (iii) its accumulated propagation distance exceeds 50 kpc. For particles that reach the observer, their arrival direction, kinetic energy, and source identity are recorded for subsequent analysis.

\subsection{Magnetars}
\label{subsec:magnetars}

Magnetars are a type of neutron stars that possess the strongest magnetic fields among known astrophysical objects in the present universe. They are inferred to have an approximately dipole external magnetic field of 10$^{14}$--10$^{16}$ G at the surface~\cite{magnetars_review_2015}. It was suggested that they could produce MMs via the Schwinger effect~\cite{Gould_PRL_2017}. The MM masses discussed in that reference have recently been excluded by an accelerator search~\cite{MoEDAL:2021vix}. However, the calculation in Ref.~\cite{Gould_PRL_2017} used the magnetic fields above the surface of the star, while the inner, non-dipole field of magnetars is possibly much stronger~\cite{magnetars_insides_1, magnetars_insides_2, magnetars_insides_3}, theoretically reaching up to 10$^{18}$ G~\cite{magnetars_insides_4}, thus potentially producing heavier MMs.

\begin{figure}[htpb]
    \centering
    \includegraphics[width=0.7\textwidth]{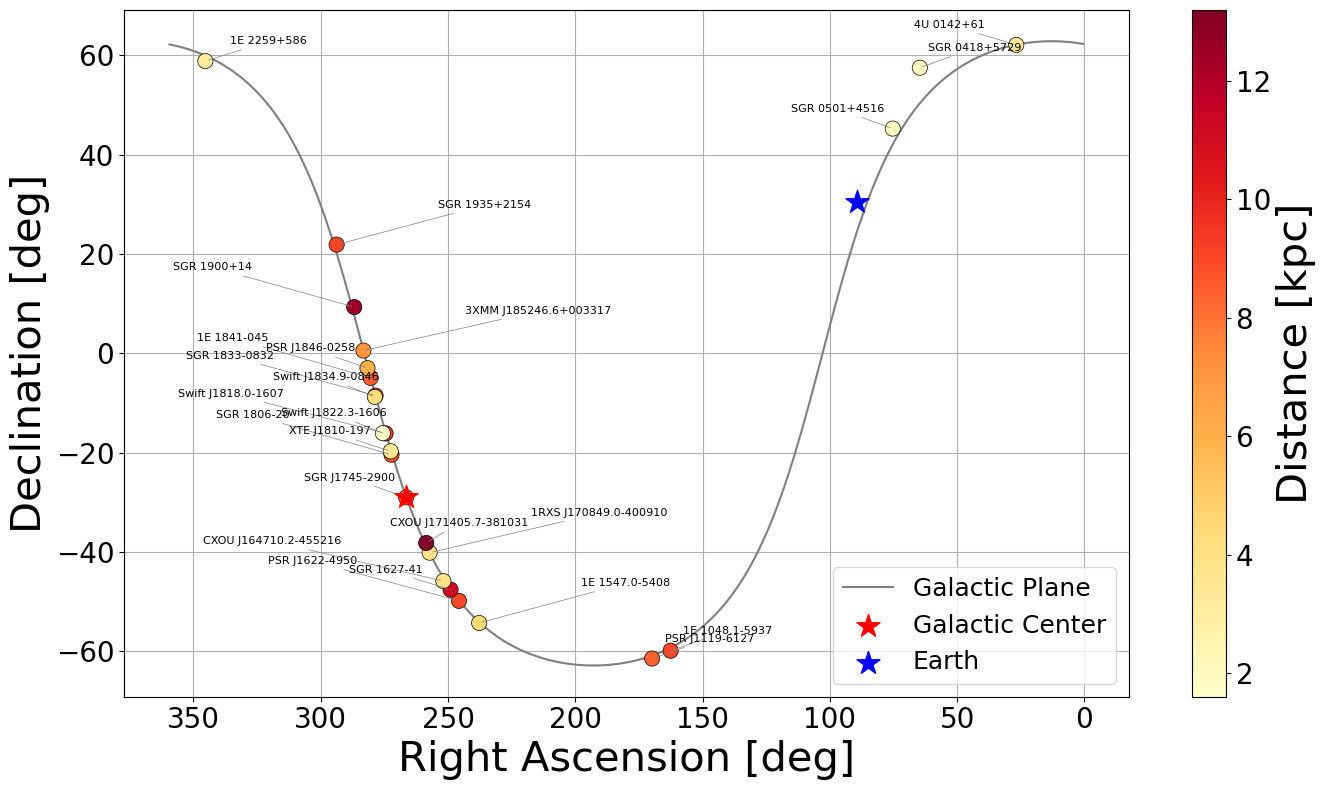}
    \caption{Sky map of selected magnetars in equatorial coordinates. The grey line corresponds to the galactic plane, the red star marks the Galactic Center, and the blue star indicates Earth's position. Color indicates distance from Earth.}
    \label{fig:magnetars}
\end{figure}

To simulate this scenario, we set the initial MM positions to those of the 24 known magnetars in the Milky Way, primarily selected from the McGill Magnetar Catalog~\cite{mcgill_magnetar_catalog}.\footnote{\url{http://www.physics.mcgill.ca/~pulsar/magnetar/main.html}} The catalog lists 24 confirmed magnetars and 6 unconfirmed candidates, along with the magnetar-like pulsar PSR J1846-0258. The six candidates are excluded because they lack data on the surface magnetic field strength, which is needed to determine the initial kinetic energy of the MMs. For three of the remaining sources, we adopt their distance estimates from newer literature: SGR 1833-0832 at 9.0 kpc~\cite{SGR_1833-0832}, SGR 1935+2154 at 9.0 kpc~\cite{SGR_1935+2154}, and Swift J1818.0-1607 at 9.4 kpc~\cite{Swift_J1818.0_1607}. We further include another magnetar-like pulsar, PSR J1119-6127~\cite{Blumer:2017ksf}, in our sample. The CXOU J010043.1-721134 and SGR 0526-66 magnetars are not included because their distances of 62.4 kpc and 53.6 kpc, respectively, place them outside the 20 kpc simulation boundary. The distances reported in the catalog correspond to observationally inferred line-of-sight (heliocentric) source distances. These are converted into Galactocentric Cartesian coordinates for use in the CRPropa propagation setup. Figure~\ref{fig:magnetars} shows a sky map of the selected magnetars.

In the case of MMs produced in magnetars' magnetic fields, the MM initial kinetic energy is set by the microphysics of the magnetar plasma that is currently poorly understood. We assume that the MMs are only accelerated outside the magnetar by the dipolar component of its magnetic field. The typical length scale over which the MMs are accelerated is therefore approximately equal to the magnetar radius (see Ref.~\cite{Gould_PRL_2017} for details). In the absence of more detailed information, we assume that the magnetar MMs start with an isotropic direction distribution and initial energy $\sim gB_{\rm mag}R_{\rm mag}$, where $B_{\rm mag}$ is the magnetic field at the magnetar surface and $R_{\rm mag}$ is the magnetar's radius. We take $B_{\rm mag}$ values from the McGill catalog. The range of possible neutron star radii is typically estimated to be $10-15~\mathrm{km}$, as determined by the neutron degeneracy pressure, the nuclear equation of state, and general relativity~\cite{Shapiro:1983du}. However, we do not have any precise measurements of the radius for most of the magnetars. An exception is 3XMM J185246.6+003317~\cite{DELIMA202452} with an estimated radius of $12.0\pm1.4~\mathrm{km}$, which we take as a representative value for all magnetars simulated in this work. Under these assumptions, for a typical magnetar's magnetic field of 10$^{15}~\mathrm{G}$, the energy an MM accumulates when accelerated from rest at the surface of the star in the dipole external magnetic field corresponds approximately to $2 \times 10^{7}$ EeV. 

\begin{figure}[htpb]
  \centering
  \begin{subfigure}[b]{0.6\textwidth}
    \centering
    \includegraphics[width=\textwidth]{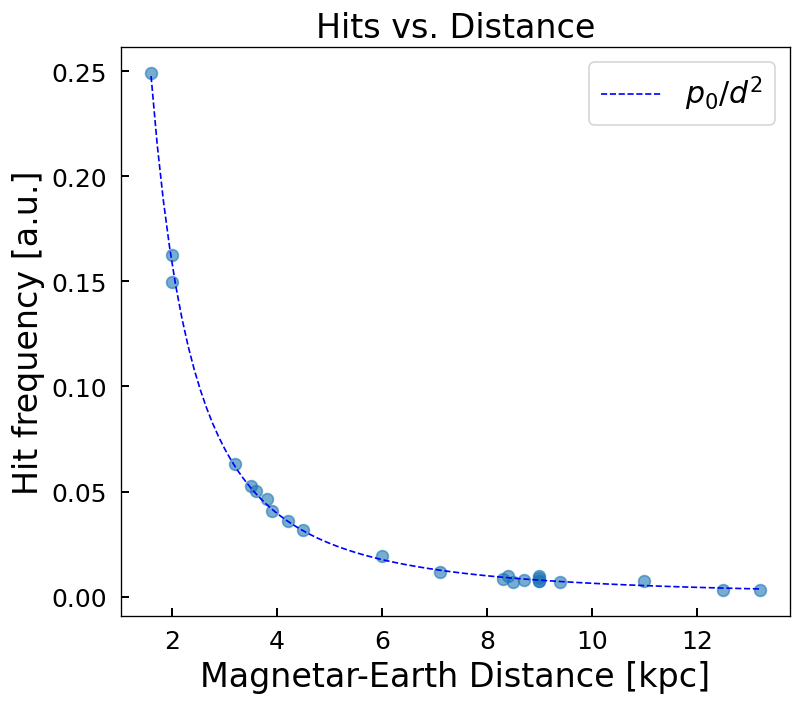}
    \caption{}
    \label{fig:mag1}
  \end{subfigure}
  \hfill
  \begin{subfigure}[b]{0.9\textwidth}
    \centering
    \includegraphics[width=\textwidth]{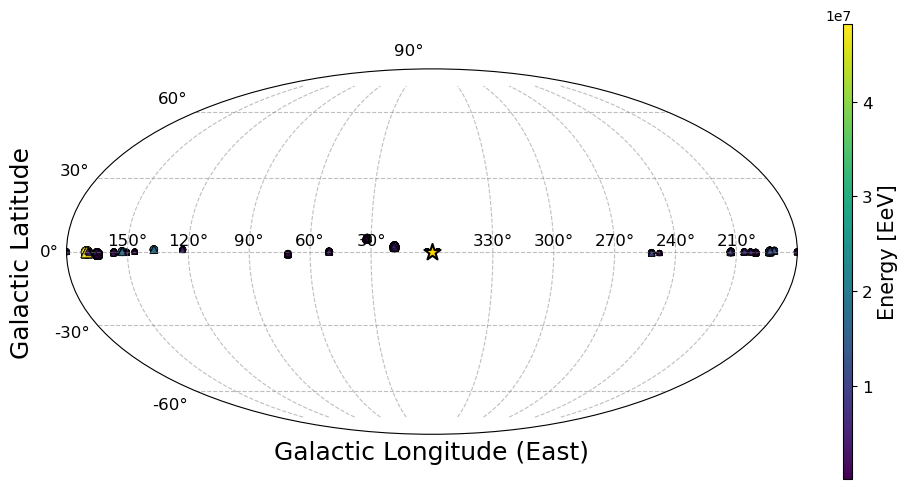}
    \caption{}
    \label{fig:mag2}
  \end{subfigure}
  \caption{Simulation results for MMs and anti-MMs originating from magnetars. (a): Relative frequency of their arrivals at Earth as a function of distance from the magnetar (blue dots). The dashed line shows the inverse-square fit. (b): Skymap of the arrival directions at Earth in Galactic coordinates for MMs ($g=+1g_{\rm D}$, circles) and anti-MMs ($g=-1g_{\rm D}$, triangles), with a mass of $0.1~\mathrm{TeV}/c^2$, propagated through the UF23 base Galactic magnetic-field model. The yellow star marks the Galactic Center.}
  \label{fig:mag}
\end{figure}

Given the large initial kinetic energies of magnetar MMs, one expects them to propagate essentially rectilinearly, ignoring the Galactic magnetic field. This is confirmed by the simulation. Figures~\ref{fig:mag1} and~\ref{fig:mag2} show the rate of arrivals vs. magnetar distance and a sky map of arrival directions for the case of a $\pm$1 $g_\mathrm{D}$ MM with 0.1 TeV/c$^2$ mass. 
As seen from the figures, MMs produced by magnetars are expected to appear as point sources in the sky, corresponding to the magnetars' location. Ignoring potential differences in the production rates, the number of MMs at Earth is inversely proportional to the square of the magnetars' distance. The distributions are essentially the same for higher charges (6 $g_\mathrm{D}$), higher masses (1 TeV/c$^2$), and different variants of the magnetic field. Both MM and anti-MM result in the same distributions, given the assumption of uniform initial directions.


\subsection{Supernova remnants}
Supernova remnants provide another potential source of Galactic MMs. Over the main sequence lifetime, MMs can be captured by the progenitor star and accumulate near its center~\cite{Frieman:1985dv}. The captured MMs may be ejected during the subsequent supernova explosion with initial kinetic energies substantially lower than those expected from magnetars. To explore this scenario, we consider two possible mechanisms that govern the kinetic energy of MMs released during a supernova explosion: escape with the expanding shock and acceleration by shock-amplified magnetic fields. We take the source positions from the Galactic SNR catalog of Ref.~\cite{chousein2026systematic}, which provides physical parameters for 64 remnants, and select 52 candidates with available estimates of distance. The midpoint is used for distances quoted as ranges.

During the free expansion phase, the ejecta expands with a typical shock velocity of $\sim 0.03~c$ without deceleration~\cite{Bamba:2022spk}. 
In the first scenario, we assume that the MMs would follow the ejecta during the free expansion phase and escape as soon as they reach the edge of the shock wave, being expelled by the magnetic fields ahead of the shock front before the field amplification. 
We therefore assume that MMs escape from the remnant at the representative shock velocity of a young SNR, $v_{\rm sh} = 0.03~c$. 
Their initial kinetic energy is thus $E_{\rm kin}^{\rm init} = (\gamma_{\rm sh}-1)mc^2$, which reduces to $mv_{\rm sh}^2/2$ in the non-relativistic limit. This yields initial kinetic energies of 450 MeV and 45 GeV for MM masses of 1 and 100 TeV/c$^2$, respectively. Because these values are considerably smaller than the energy gained during propagation through the Galactic magnetic field, their subsequent trajectories are dominated by Galactic acceleration.

In the second scenario, we consider additional acceleration within the turbulent magnetic fields in front of the shock wave amplified by the supernova~\cite{Bell:2013kq, Blasi:2013rva}. In this case, the MMs would not escape the shock wave before the amplification process takes place. We adopt a characteristic magnetic field strength $B$ = 100 \textmu G, a coherence length $L$ = 0.001 pc, and an acceleration region of size 0.1 pc. Assuming that the field orientation varies randomly across coherence cells, we estimate the accumulated kinetic energy via a random-walk model, $E_{\rm kin}^{\rm init} = |g|BL\sqrt{N}$, where $N$ is the total number of coherent steps within the acceleration region. This gives characteristic initial kinetic energies of 63 PeV and 380 PeV for magnetic charges of 1 $g_{\rm D}$ and 6 $g_{\rm D}$, respectively. 

\begin{figure}[htpb]
    \centering
    \includegraphics[width=0.9\textwidth]{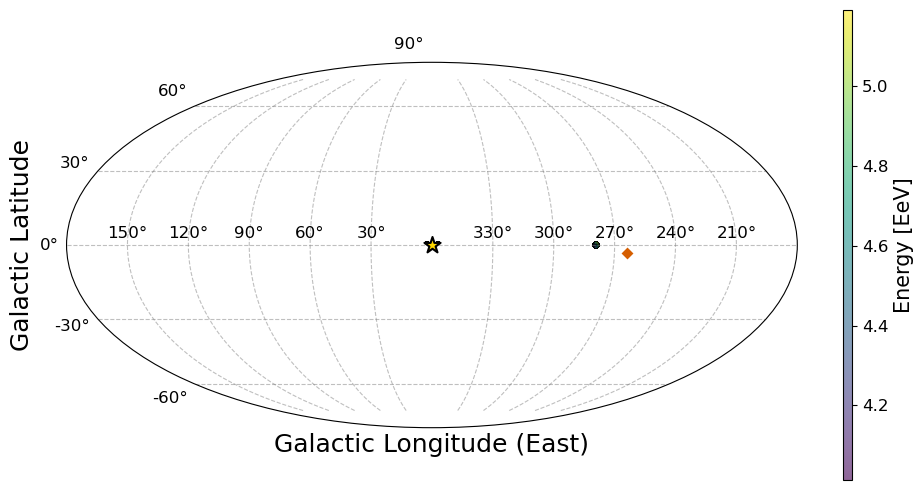}
    \caption{Skymap of the arrival directions of MMs ($m = 100~\mathrm{TeV}/c^2$, $g = g_{\rm D}$) at Earth in Galactic coordinates for the shock-amplified SNR scenario. All arriving events originate from Vela. The arrival directions of the MMs are shown as circles colored according to their arrival kinetic energy. The orange diamond indicates Vela's position, and the yellow star marks the Galactic Center.}
    \label{fig:skymap_arrival_snr}
\end{figure}

\begin{figure}[htpb]
    \centering
    \includegraphics[width=\textwidth]{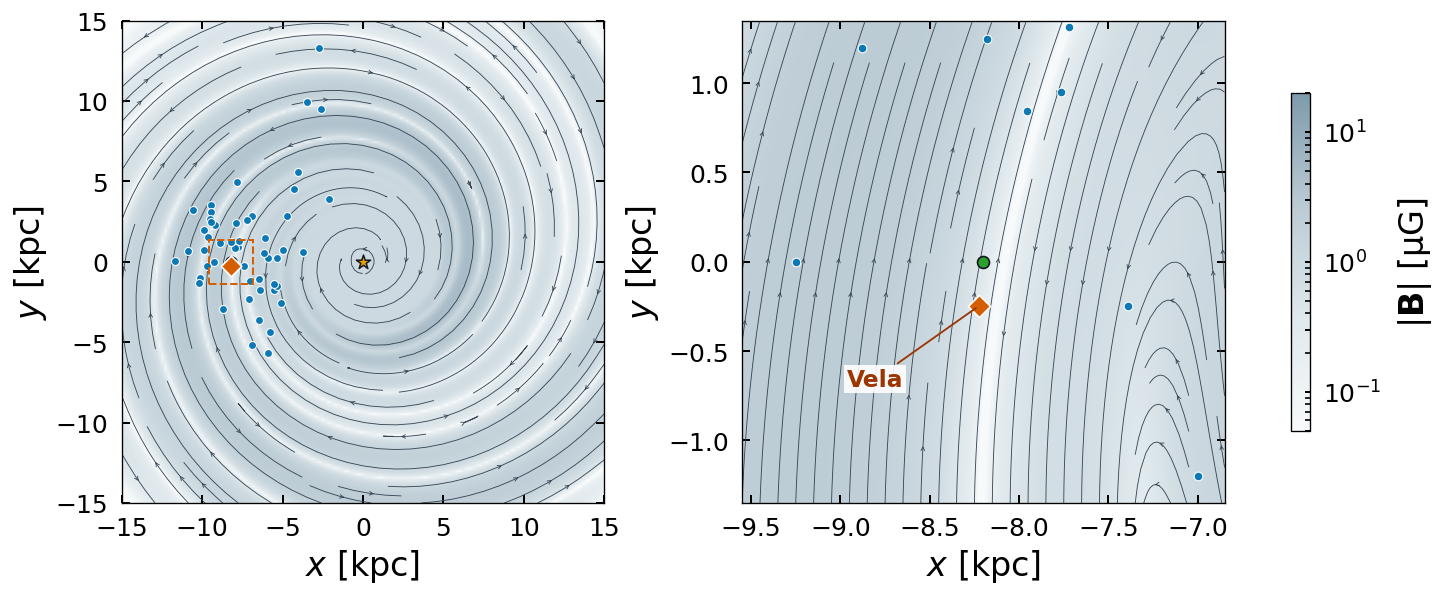}
    \caption{Projected locations of 52 selected SNRs in the UF23 base model. The left panel shows the full Galactic disk, while the right panel zooms into the dashed box on the left. The orange diamond denotes Vela, the green circle marks Earth, the yellow star indicates the Galactic Center, and the blue dots represent the remaining SNRs.}
    \label{fig:snr_positions}
\end{figure}

For both scenarios, we simulate MMs with masses of 1 and 100 TeV/c$^2$ and magnetic charges of 1 $g_{\rm D}$ and 6 $g_{\rm D}$. The simulation results show that Vela is the only SNR among the 52 selected sources from which MMs reach the Earth observer. As shown in Figure~\ref{fig:skymap_arrival_snr}, their arrival directions cluster tightly near Vela's position in the sky, with EeV-scale arrival kinetic energies comparable to those of UHECRs.
Located approximately 0.25 kpc from Earth, Vela sits in a region where the local magnetic field lines directly connect the remnant to Earth (see Figure~\ref{fig:snr_positions}). 
Despite their initially isotropic directions, all the MMs are accelerated along the local magnetic field lines. Anti-MMs also follow the magnetic field, but with an opposite magnetic charge, they accelerate in the reverse direction, moving away from the observer. MM arrivals therefore depend strongly on the local magnetic field topology between the source and Earth, rather than just their initial emission directions. We find that all MMs injected from Vela reach the observer in our first scenario, whereas this fraction decreases to around 97\% in the shock-amplified benchmark. This can be attributed to the higher initial kinetic energy in the latter scenario, which makes the MMs slightly less sensitive to the magnetic field. In neither scenario do MMs from the remaining SNRs reach the observer. One important caveat is that incorporating a turbulent magnetic field could disrupt this magnetic alignment and alter these results. Note also that these fractions should be interpreted in light of the finite size of the Earth observer adopted in our simulations, rather than as the actual probabilities of MMs reaching Earth.

\section{Summary}
\label{sec:summary}

In this paper, we have presented a dedicated plugin that extends the CRPropa simulation framework to track magnetically charged particles, namely MMs and dyons. While CRPropa is widely used to model the propagation of CRs and secondary particles, its native modules primarily target ultra-relativistic, electrically charged particles. To overcome this limitation, our plugin introduces new containers to store MM mass and magnetic charge alongside inherited properties, and implements finite-mass relativistic kinematics to cover both non-relativistic and ultra-relativistic regimes. The trajectories are simulated using two updated propagators based on BP and CK algorithms, coupled with a continuous radiation-loss module derived via electromagnetic duality. The plugin retains compatibility with existing CRPropa interfaces and magnetic field models.

We validate the plugin against analytical solutions across a broad parameter space, spanning non-relativistic GUT-scale MMs ($m = 10^{13}$ TeV/c$^2$) to ultra-relativistic light MMs ($m = 0.1$ TeV/c$^2$), with magnetic charges from $g_{\rm D}$ to 6 $g_{\rm D}$, and field strengths from Galactic (B = 4 \textmu G) to intergalactic (B = $10^{-4}$ nG) scales. For all tested cases -- one-dimensional, two-dimensional, and helical dyon trajectories -- over Galactic propagation distances, relative position errors remain below 0.01\%, while gyroradius conservation and cumulative radiative energy losses agree closely with analytical predictions.

To validate the full simulation pipeline of our plugin, we also perform application-level tests by propagating MMs from two potential Galactic sources -- magnetars and SNRs -- through the UF23 magnetic field model. Ultra-energetic MMs accelerated by magnetars propagate nearly rectilinearly, appearing as point-like sources whose arrival fluxes scale inversely with the square of the source distance. In contrast, lower-energy MMs from SNRs are strongly guided by the coherent local magnetic field topology. These tests show good agreement with analytical solutions and physical expectations, which supports the use of the plugin for quantitative studies of cosmic MM propagation.

\acknowledgments
We thank Cole Christie for creating the monopole plugin and Rafael Alves Batista for helpful discussions about CRPropa. This work is supported in part by the National Natural Science Foundation of China under grant No. W2631002. 

\section*{Data availability}
The UHECR propagation simulations were performed using the publicly available software package CRPropa 3.2.1~\cite{crpropa_2022}. MM propagation was implemented using an external CRPropa plugin developed specifically for particles with magnetic charge. The original plugin is available at \url{https://github.com/chchristie/monopole/tree/main}. All simulations for this work were performed with an updated version of the plugin that fixes a few small issues and adds new features. We plan to merge these updates into the official repository; in the meantime, the updated version is available upon reasonable request.

\section*{AI Use Statement}
The authors used an AI-based language tool to assist with proofreading and editing the manuscript. No AI tools were used for data generation, analysis, or scientific decision-making. The authors take full responsibility for the integrity and accuracy of the work.

\bibliographystyle{JHEP} 
\bibliography{main}  

\end{document}